\documentclass[doublecol]{epl2} 
\usepackage{bm}
\usepackage[dvipsnames]{xcolor}
\usepackage{amsmath}
\usepackage{amssymb}
\usepackage{float}
\usepackage{pdfpages}

\title{Order-to-disorder transition in 2D 
polydisperse colloids}

\author{L.~M. Carenza~\inst{1} \and O. Harber~\inst{2} \and G. Gonnella\inst{1}  \and J.~H.~J. Thijssen~\inst{2} \and D. Marenduzzo~\inst{2}}
\shortauthor{L.~M. Carenza \etal}

\institute{                    
  \inst{1} Dipartimento  Interateneo di  Fisica, Universit\`a  degli  Studi  di  Bari  and  INFN,
        Sezione  di  Bari,  via  Amendola  173,  Bari,  I-70126,  Italy.\\
  \inst{2} SUPA, School of Physics and Astronomy, University of Edinburgh, Edinburgh EH9 3FD, United Kingdom.
}

\abstract{We study the order-to-disorder transition in a two-dimensional colloidal monolayer, induced by increasing size polydispersity $\Delta$, using computer simulations. By measuring the local and global $\psi_6$ parameter measuring orientational order, its variance and histograms, we find that the critical polydispersity above which quasi-long-range order is destabilised is around $7-9\%$, and weakly dependent on density. By measuring the mean square displacements diffusivity and the timescales for bond rearrangement, we also show that disordered states can either be dynamically arrested, with glass-like or solid-like characteristics, at high $\phi$ and moderate $\Delta$, or mobile, and fluid-like, at lower $\phi$ or higher $\Delta$. The dynamics at intermediate $\Delta$ and quenched configurations is focussed along grain boundaries and domain walls.
}

\begin{document}

\maketitle

\section{Introduction}

Melting in two-dimensional (2D) systems represents a classic problem in statistical mechanics. Unlike in their three-dimensional counterparts, in 2D systems there cannot be true long-range positional order, due to the Mermin-Wagner theorem~\cite{mermin1966}. 
2D systems instead undergo melting driven by the unbinding of topological defects, as described by the Kosterlitz-Thouless-Halperin-Nelson-Young (KTHNY) theory~\cite{Kosterlitz1973,Halperin1978,Strandburg1988}. 
Subsequent large-scale simulations established that melting typically involves a two-step melting scenario featuring an intermediate \emph{hexatic} phase, characterized by short-range positional order alongside quasi-long-range orientational order~\cite{bernard2011,li2020,kapfer2015,klamser2018}. This is distinct from the solid phase, which entails quasi-long-range positional order, as well as long-range orientational order. 

Theories on 2D melting typically consider strictly monodisperse suspensions. However, in physical realisations, colloidal suspensions are invariably polydisperse, with size polydispersity typically at least $\Delta \approx 1-6\%$~\cite{pusey1987effect,arif2025impact,auer2001suppression}. A fundamental question then arises~\cite{botet2016polydisperse,phan1998effects,vanderlinden2013effect}: what is the critical polydispersity beyond which quasi-long-range orientational order is completely destroyed, rendering the system amorphous, or fluid? In this work, we address this question. For simplicity and concreteness, we will mostly focus on the transition between quasi-long-range hexatic orientational order and disordered phase, and we will only show the phase with quasi-long-range positional order in the phase diagram for completeness.

\begin{figure}
    \centering
    \includegraphics[width=.97\linewidth]{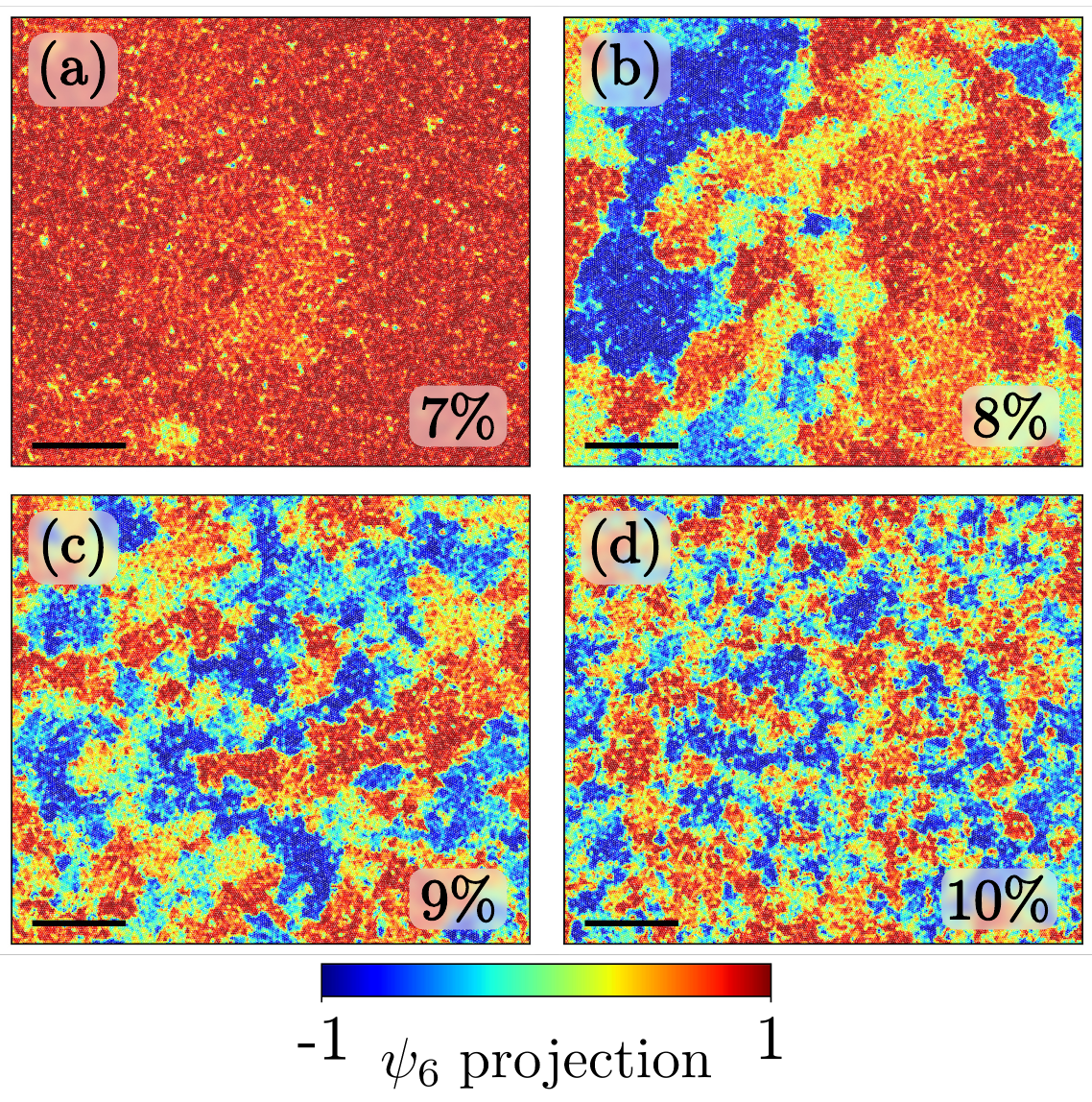}
    \caption{
    Snapshots of configurations at fixed packing fraction $\phi=0.78$ and varying polydispersity [7\%:10\%].
    Particles are coloured according to the projection
    ⟨$\psi_j \cdot \hat e_\psi$⟩, where $\psi_j = (\mathrm{Re}(\psi_{6,j}), \mathrm{Im}(\psi_{6,j}))$, and $\hat e_\psi$ is unit vector pointing in the direction of the system average $\sum_j\psi_j/N$.
    Red indicates hexatic parameter aligned with the mean orientation, blue indicates hexatic order misaligned by $30^\circ$, other colours represent intermediate orientations or disordered regions. The black bar in each panel corresponds to $50\langle\sigma_i^d\rangle$.}
    \label{fig1}
\end{figure}

\begin{figure*}
    \centering
    \includegraphics[width=.82\linewidth]{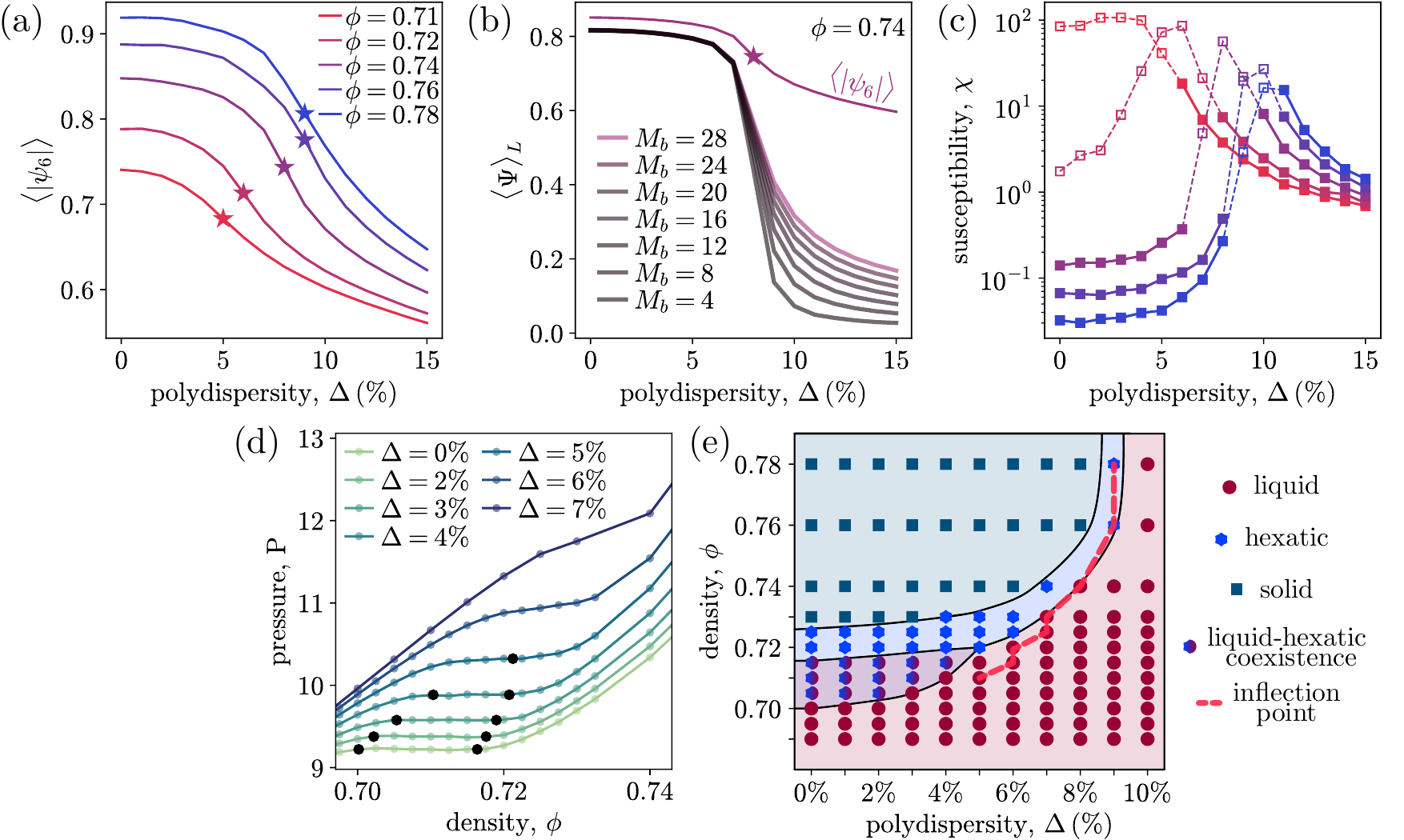}
    \caption{(a) Average local hexatic order parameter $\langle|\psi_6|\rangle$ for various densities as a function of the polydispersity $\Delta$. Stars point to the inflection point for each given density.  (b) Global hexatic order parameter as a function of polydispersity at fixed density $\phi=0.74$ for sub-box sizes $L=\sqrt{L_x L_y}/M_b$. The top line is the corresponding $\langle|\psi_6|\rangle$ from panel (a). (c) Orientational susceptibility as a function of the polydispersity for the densities of panel (a) (same colours). (d) Pressure of the system for different values of polydispersity as a function of the density. Black dots mark the coexistence densities given by the equal-area construction on a polynomial fit of each curve. (e) Phase diagram for the Gaussian polydisperse system. The dashed red line represents the inflection point of the local hexatic order parameter from panel (a). 
    }
    \label{fig2}
\end{figure*}

Previous numerical and theoretical studies~\cite{pronk2004,sampedro2019melting,10.1063/1.2897794,castagnede2025} found that particle polydispersity suppresses crystallisation and shifts phase boundaries toward higher packing fraction, identifying a critical polydispersity of roughly $\Delta \simeq 7-9\%$, beyond which crystallisation is no longer observed. These studies focused primarily on thermodynamic equations of state and global order parameters. Here we provide a complementary analysis, based on a statistical mechanics characterisation of the polydispersity-induced order-to-disorder transition between an ordered phase with quasi-long-range orientational order, and a disordered phase.  

Specifically, we employ Langevin dynamics simulations to study the local and global orientational order of polydisperse 2D disks over a wide range of size polydispersity $\Delta$, and for different values of the packing fraction $\phi$. By computing order parameter susceptibility, and full complex probability density functions (PDFs), we provide a theoretical underpinning for the polydispersity-induced transition, which occurs around $\Delta_c\simeq 7-9\%$. Additionally, we unveil a close link between the structure and dynamics of the monolayer. These results show that the disordered state is not always a fluid-like system: at high $\phi$ and intermediate $\Delta$, the system can become dynamically arrested in a glass-like state with heterogeneous motion concentrated along grain boundaries and domain walls, and only higher $\Delta$ or lower $\phi$ yield a mobile, liquid-like state. We conclude with a discussion of this transition with respect to other related studies of melting and solid-to-liquid and glass-to-liquid transitions in related models.

\begin{figure*}
    \centering
    \includegraphics[width=1.\linewidth]{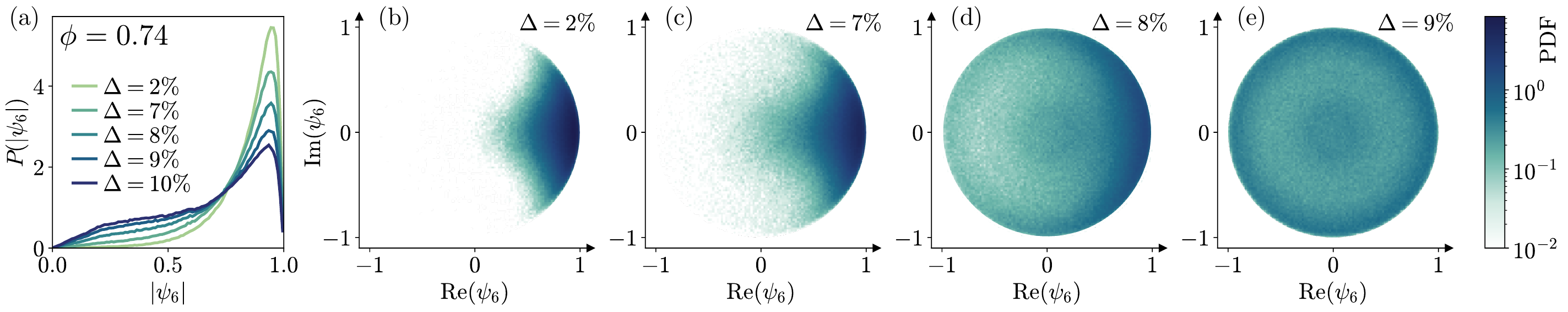}
    \caption{(a) Probability density function of the modulus of the hexatic order parameter for different values of polydispersity $\Delta$ at fixed density $\phi=0.74$. Probability density function for the complex hexatic order parameter for $\Delta = 2\%$ (b), $\Delta = 7\%$ (c), $\Delta = 8\%$ (d), and $\Delta = 9\%$ (e).}
    \label{fig3}
\end{figure*}

\section{Model}
We study a two-dimensional system of $N=256^2$ polydisperse particles of size $\sigma_i^d$ whose coordinates evolve according to the underdamped Langevin equation
\begin{equation}
\label{eq:langevin}
    m_i \ddot{\bm{r}}_i = -\gamma_i \dot{\bm{r}}_i - \bm{\nabla}_i U + \sqrt{2 \gamma_i k_BT} \ \bm{\xi}_i \,,
\end{equation}
where $m_i$ and $\gamma_i$ are the mass and the damping coefficient of particle $i$, $k_BT$ the temperature, and $\bm\xi_i$ is a Gaussian white noise with zero mean and unit variance, $\langle \xi_{i\alpha}(t)\rangle = 0$ and
$\langle \xi_{i\alpha}(t)\,\xi_{j\beta}(t')\rangle
= \delta_{ij}\,\delta_{\alpha\beta}\,\delta(t-t')$.
The potential energy $U=\sum_{i<j} U_{\mathrm{Mie}}(r_{ij})$, with $r_{ij} = |\bm r_i - \bm r_j|$, is a sum over all pairs of a purely repulsive Mie interaction, 
\begin{equation}
    U_{\mathrm{Mie}}(r_{ij}) = 4\varepsilon \left[ (\sigma_{ij}/r_{ij})^{64} - (\sigma_{ij}/r_{ij})^{32} \right]+\varepsilon, 
    \label{potential}
\end{equation}
truncated and shifted at its minimum, $r_c = 2^{1/32}\sigma_{ij}$, with $\sigma_{ij} = (\sigma_i+\sigma_j)/2$. 
The effective interaction distance of each pair is its Barker-Henderson diameter \cite{barker1967perturbation}, $\sigma^d_{ij} = \int_0^{r_c} dr \left[1-e^{-U_{\mathrm{Mie}}(r)/k_BT}\right]=c\sigma_{ij}$, so that $\sigma^d_i = c\sigma_i$. 
We express all quantities in reduced units, setting $k_B T = \varepsilon = 1$ fixing the mean diameter $\langle \sigma_i^d \rangle = 1$ as the unit of length and the mass $m$ of a particle of mean diameter as the unit of mass, so that the unit of time is $\tau = \langle \sigma^d_i\rangle \sqrt{m/\varepsilon}$;
the mass of each particle is determined by its size through $m_i = (\sigma_i^d)^3$, as for a sphere of uniform density, and its damping coefficient through $\gamma_i=\sigma_i^d$, as for Stokes drag. Eq.~\eqref{eq:langevin} is integrated with a time step $\delta t = 5\times 10^{-4}\tau$.
The diameters are drawn from a Gaussian distribution, shifted and scaled so that each sample has mean $\langle \sigma^d_i\rangle$ and size polydispersity $\Delta$, quantified by the relative standard deviation,
\begin{equation}
    \Delta = \frac{\mathrm{SD}(\sigma_i^d)}{\langle \sigma_i^d \rangle},
\end{equation}
which we vary from the monodisperse limit, $\Delta=0\%$, up to $\Delta = 15\%$ in steps of $1\%$. 
Finally, we explore different packing fractions $\phi = \frac{\pi}{4A}\sum_i (\sigma_i^d)^2 = \pi N \langle{\sigma_i^d}\rangle^2 (1+\Delta^2)/4A$, where $A=L_xL_y$ is the area of the periodic box with $L_y/L_x=\sqrt 3/2$ to accommodate a hexagonal lattice.
We prepare the system in two ways. Random-start configurations are obtained from random particle positions, whose overlaps are removed with a soft repulsion for $6 \times 10 ^ 3\,\tau$, whereas lattice-start configurations are obtained by placing the particles on a triangular lattice. Unless explicitly stated otherwise, we refer to random-start configurations throughout the remainder of the text.

\section{Results}
\subsection{Structural features of the order-to-disorder transition}
To see how size polydispersity disrupts orientational order, we first consider the system at fixed density $\phi=0.78$. At $\Delta=7\%$ (Fig.~\ref{fig1}(a)), the system remains uniformly ordered, with few defects and small misaligned patches. Increasing polydispersity to $\Delta=8\%$ (Fig.~\ref{fig1}(b)), the system arranges into a multitude of finite sized hexatic grains, which become progressively smaller as the polydispersity increases up to $9$ and $10\%$ (Fig.~\ref{fig1}(c-d)).
This domain pattern is a result of the quench from random initial particle positions and subsequent slow time evolution, making it dependent on the specific realization \cite{lavergne2017anomalous}. 
At this density the system does not relax within the simulation time, and the same states prepared from a lattice remain globally ordered up to $\Delta=9\%$.
While this qualitative behaviour holds across all explored densities, the relaxation time depends on both polydispersity and density, as we analyse in further detail below.

\begin{figure*}
    \centering
    \includegraphics[width=1.\linewidth]{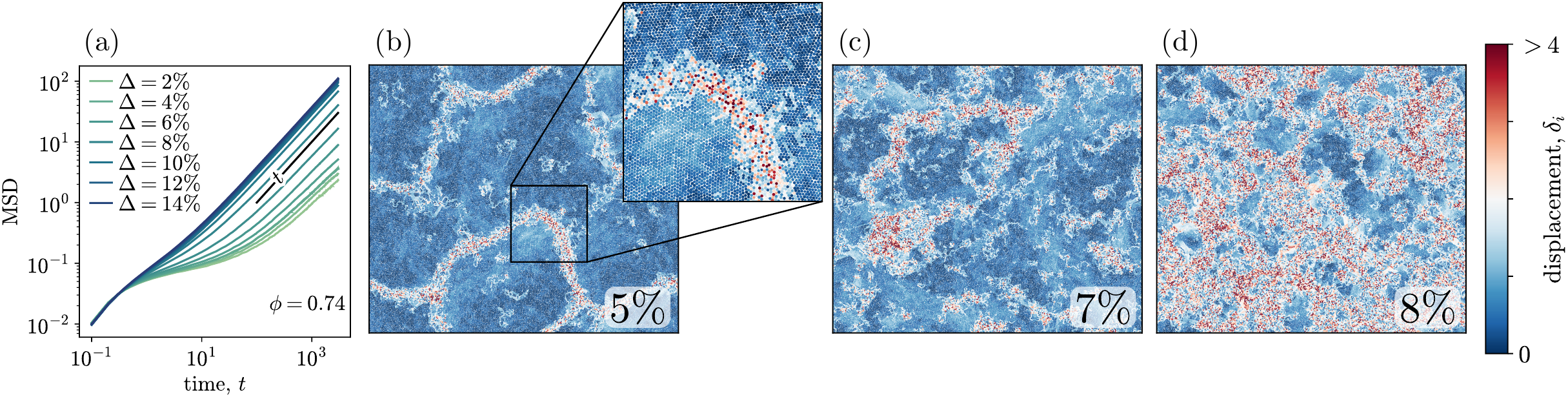}
    \caption{(a) Mean squared displacement (MSD) as a function of time at fixed density ($\phi=0.74$) for different values of polydispersity $\Delta\in [1\%,15\%]$ averaged over different runs. The black line shows the diffusive slope $\propto t$. (b-d) Displacement $\delta_i$ of each particle over the last $\delta t= 250 \,\tau$ in panel (a), at $\phi=0.74$, for $\Delta = 5\%$ (b), $7\%$ (c) and $8\%$ (d) to show the polydispersity dependent melting.  The inset of (b) shows the localization of faster moving particles on grain boundaries.}
    \label{fig4}
\end{figure*}

To quantify the loss of order for different packing fraction $\phi$, we employ the local hexatic order parameter 
\begin{equation}
    \psi_{6,j} = \frac{1}{N_j}\sum_{k=1}^{N_j} e^{i6\theta_{jk}},
\end{equation}
where $\theta_{jk}$ is the angle between the $x$ direction and the bond vector connecting the particle $j$ to its $k$-th Voronoi neighbour. 
The hexatic order parameter is a complex number, and its ensemble-averaged modulus, $\langle|\psi_6|\rangle$, decreases smoothly with increased polydispersity $\Delta$ across all packing fractions $\phi \in [0.71:0.78]$ (Fig.~\ref{fig2}(a)). 
Although the local hexatic order parameter alone cannot precisely determine the location of the liquid-hexatic transition, its inflection point marks the rapid breakdown of the sixfold order, providing a first estimate for the transition threshold (dashed line in Fig.~\ref{fig2}(e)).
For a more quantitative measurement of the critical polydispersity $\Delta_c$ we measure how the global hexatic order parameter behaves at different length scales. The coarse-grained hexatic order parameter is defined by dividing the total system into $M_b \times M_b$ sub-boxes, each containing $n_b$ particles:
\begin{equation}
    \Psi_b = \frac{1}{n_b} \left | \sum_{j \in b }\psi_{6,j} \right|.
\end{equation}
Averaging $\Psi_b$ over all sub-boxes results in the scale-dependent global hexatic order parameter $\langle\Psi\rangle_L$.
At density $\phi=0.74$ (Fig.~\ref{fig2}(b)) all subdivisions collapse and decrease slightly for polydispersity lower than $6\%$. However, the curves separate broadly for higher polydispersivity $\Delta > 7 \%$ as smaller sub-box sizes show markedly higher $\langle\Psi\rangle_L$. 
This reduction with increasing sub-box size $L$ occurs because larger sub-box sizes average over several independently oriented domains, highlighting the disappearance of macroscopic orientational order.
The collective fluctuations accompanying this loss of order can be quantified by the sub-box orientational susceptibility 
\begin{equation}
    \chi_L = \frac{L^2}{k_BT} ( \langle\Psi_b^2\rangle - \langle\Psi_b\rangle^2).
\end{equation}
Here, $L^2=L_x L_y/M_b^2$ is the area of each $(L_x/M_b) \times (L_y/M_b)$ sub-box, defining an effective linear scale $L=\sqrt{L_x L_y}/M_b$, that preserves the aspect ratio $L_y/L_x = \sqrt{3}/2$ of the periodic simulation cell.
To avoid non-equilibrium finite-grain effects arising from the slow coarsening of random quenches in the ordered regime, $\langle \Psi \rangle_L$ and $\chi_L$ are evaluated from lattice-start configurations at low polydispersities and from random-start configurations at higher polydispersities. The two protocols have been checked to produce equivalent results in the liquid, where the dynamics of the system relax faster.
Where finite-size analysis holds, it is possible to extrapolate the thermodynamic limit of susceptibility $\chi_\infty = \lim_{L\to\infty} \chi_L $ (filled symbols in Fig.~\ref{fig2}(c)). However, near the transitions and at liquid-hexatic coexistence, the growing orientation length becomes comparable to the sub-box size, and the extrapolation breaks down \cite{weber1995melting} (open symbols for the largest system subdivision in Fig.~\ref{fig2}(c)).

Approaching the transition from the disordered liquid phase (decreasing $\Delta$) causes $\chi_\infty$ to grow by nearly an order of magnitude, which reflects the onset of large orientationally correlated domains prior to ordering. As expected, instead, deep within the ordered regime, orientational fluctuations are strongly suppressed and $\chi_\infty$ remains small. Between the two regimes, the susceptibility exhibits a pronounced peak corresponding to the point of maximal sub-box orientational fluctuations, providing an estimation for the transition polydispersity $\Delta_c$. Tracing the maximum susceptibility across different packing fractions reveals that the critical polydispersity shifts systematically towards higher values with increased density. These peaks agree, within $1\%$ in $\Delta$, with the inflection points for the mean local hexatic order parameter $\langle |\psi_6| \rangle$.

Notably, the high susceptibility values observed at low packing fractions, for $\phi=0.71$ and $\Delta < 5\%$ or $\phi=0.72$ and $3\% \leq\Delta \leq 5\%$, arise from the coexistence of two phases. This is confirmed by the pressure equations of state $P(\phi)$ (Fig.~\ref{fig2}(d)) for $\Delta \leq 6\%$. In the monodisperse limit, $P(\phi)$ exhibits a flat coexistence plateau spanning $0.7 \leq \phi \leq 0.716$, compatible with the first order transition for hard disks \cite{bernard2011}.
As $\Delta$ increases, the pressure rises and the coexistence plateau progressively narrows and shifts towards higher surface densities. At $\Delta = 6\%$, the flat plateau disappears, suggesting a crossover from a first-order to a continuous transition. Note, however, that at higher polydispersities a loop (or plateau) in $P(\phi)$ computed in this ensemble is no longer a reliable indicator of a first-order transition, since size fractionation can allow coexisting phases to adopt different compositions \cite{wilding2010phase}.
These findings are summarised in the phase diagram shown in Fig.~\ref{fig2}(e). Specifically, the liquid-hexatic coexistence region at low polydispersities is obtained via an equal-area construction on a 7-th order polynomial fit of the pressure $P(\phi)$ (black dots in Fig.~\ref{fig2}(d)), whereas the solid and hexatic phases are identified from the positional and orientational correlation functions, which are provided in the Supplementary Material.

The loss of orientational order across the transition at $\phi=0.74$ is reflected in the probability density function (PDF) of the local hexatic order parameter $\psi_6$.
The distribution of the modulus $P(|\psi_6|)$ has a peak at $|\psi_6|\approx0.95$ for all polydispersities, which falls steeply from $\Delta = 2\%$ to $\Delta = 10\%$, accompanied by a rise in its tail for $\lvert \psi_6 \lvert<0.7 $ (Fig.~\ref{fig3}(a)).
The loss of macroscopic orientational coherence is captured by the distribution of $\psi_6$ in the complex plane, evaluated after rotating each configuration to align its mean orientation with the positive real axis. From $\Delta = 2\%$ to $\Delta = 7\%$, the probability density remains localised near the positive real axis (Fig.~\ref{fig3}(b-c)), reflecting a coherent bond orientation across the system. Increasing the polydispersity to $\Delta = 8\%$ causes the distribution to spread to a ring of $|\psi_6|\approx 1$ and an inner circle around the center (Fig.~\ref{fig3}(d)).
The progression from locked bond orientation at $\Delta \leq 7\%$ to an isotropic phase distribution at $\Delta = 9\%$ (Fig.~\ref{fig3}(e)) provides the microscopic counterpart to the macroscopic drop of the coarse-grained hexatic order parameter $\langle \Psi \rangle_L$ across the transition (Fig.~\ref{fig2}(b)). In other words, the data suggest that at high polydispersity there are more, smaller, randomly oriented crystalline domains. 

\subsection{Dynamical features of the order-to-disorder transition}
The breakdown of macroscopic orientational coherence finds its dynamical counterpart in a steep increase of the mean-squared displacement, $\mathrm{MSD}(t) = \sum_i |\bm{r}_i(t)-\bm{r}_i(0)|^2/N$ evaluated in the centre-of-mass frame, as a function of polydispersity at fixed density. At $\phi=0.74$ the MSD of random-start configurations, grows subdiffusively at long times for $\Delta \leq 5\%$, whereas its growth progressively steepens with increasing polydispersity and becomes diffusive for $\Delta \geq 8 \%$ (Fig.~\ref{fig4}(a)). 
The final value of the mean-squared displacement increases by almost 2 orders of magnitude at different polydispersities, with the most rapid growth happening close to the hexatic-liquid transition.
When a random state is quenched, the sample tends to reorganise into a polycrystalline structure (Fig.~\ref{fig1}), which is reflected in the displacements of each particle over time, $\delta_i(t) = |\bm{r}_i (t+\delta t) - \bm{r}_i (t)|$. While the hexatic domains grow smaller with polydispersity, due to a slower coarsening after the quench, the largest displacements are localised along the grain boundaries, whose total length grows with polydispersity (Fig.~\ref{fig4} (b-c)). Notably, particles along the boundary move by several diameters, while particles in the grain show almost no displacement (inset of Fig.~\ref{fig4}(b)). Increasing the polydispersity to $\Delta = 9\%$, the system becomes fluid-like and the displacements become almost homogeneous (Fig.~\ref{fig4}(d)).

\begin{figure}
    \centering
    \includegraphics[width=1.\linewidth]{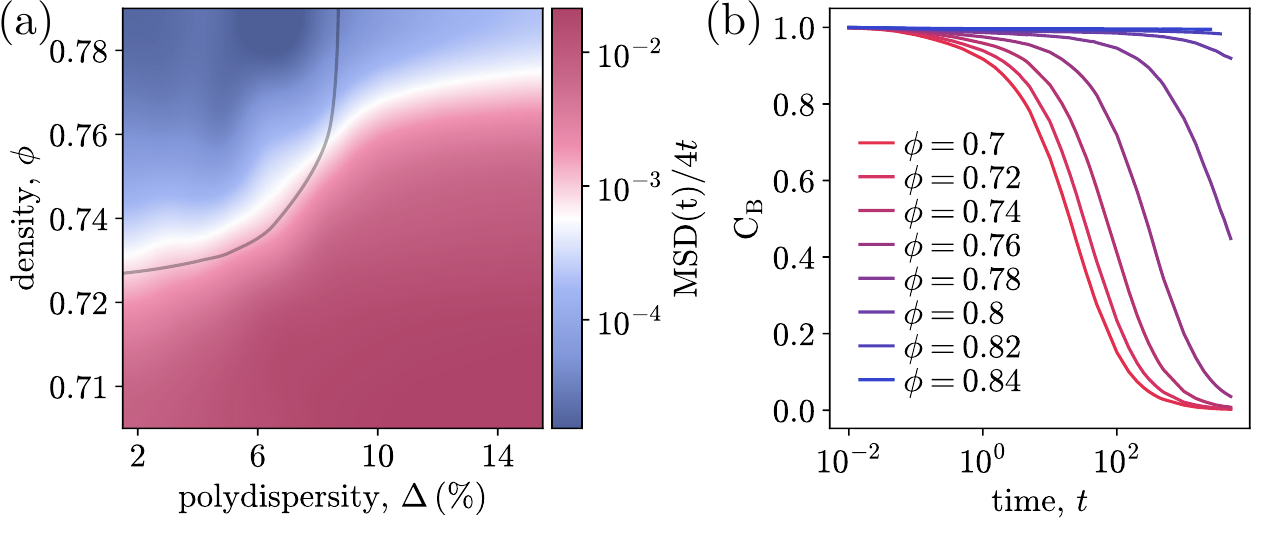}
    \caption{(a) Plot of the apparent diffusion coefficient $\mathrm{MSD}(t)/(4t)$ at fixed time $t = 3000\,\tau$ as a function of $\Delta$ and $\phi$, distinguishing fluid-like regimes from slow, dynamically arrested regimes. The grey line represents the boundary of the solid phase from Fig.~\ref{fig2}(e). (b) Temporal cage correlation function~\cite{quarante2026} $C_B(t)$ at fixed polydispersity $\Delta = 12\%$ for packing fractions $\phi \in [0.70, 0.84]$, showing full relaxation at lower $\phi$ and significant slowing down as $\phi$ increases. 
    }
    \label{fig:fig5}
\end{figure}

At $\phi=0.74$, the disordered state beyond $\Delta_c$ exhibits homogeneous, diffusive motion, leaving open whether it remains fluid at higher densities. 
The apparent diffusion coefficient $\mathrm{MSD}(t)/4t$, evaluated at the same fixed time for all cases ($t=3000\,\tau$), maps how mobility depends on both polydispersity, and density (Fig.~\ref{fig:fig5}(a)). 
For $\Delta < \Delta_c$ at sufficiently high densities, the reduced apparent diffusivity reflects the structural order of the solid and hexatic phases. At intermediate densities ($\phi \approx 0.74$), increasing polydispersity across $\Delta_c$ produces an increase in mobility of up to two orders of magnitude, reflecting the transition from ordered states to the liquid.

In addition to MSD, which follows the displacement of each particle, the bond-breaking correlation function follows the changes in its local environment. At $t=0$, the $n_i(t)$ neighbours of particle $i$ are identified as its Voronoi neighbours, and the fraction of these neighbours still within a threshold distance $r_{ij}/\sigma_{ij}<1.5$ at time $t$ defines the bond-breaking correlation function \cite{quarante2026}:
\begin{equation}
    C_B(t)=\frac{1}{N}\sum_i \frac{n_i(t \vert 0)}{n_i(0)}.
\end{equation}
Unlike the MSD, $C_B$ is blind to the collective drift of particles with their cages \cite{vivek2017long}.
At $\Delta = 12\%$, $C_B(t)$ relaxes fully for $\phi<0.76$, while increasing the density further causes a steep increase in the relaxation time (Fig.~\ref{fig:fig5}(b)). 
Specifically, for $\phi<0.74$, $C_B(t)$ decays to zero within $t\sim10^3\,\tau$, reflecting the rapid neighbour exchange typical of fluid-like relaxation. At $\phi=0.76$, the decay shifts to noticeably longer times, while the correlation still relaxes almost entirely by $5\times10^3$.
At higher packing fractions, relaxation slows down further at $\phi=0.78$, and for  $\phi \geq 0.8$ only a small fraction of bonds are broken within $t=5\times 10^3\,\tau$, signalling persistent caging and dynamical arrest, typical of a glassy state. 
Structural relaxation in dense systems is also commonly characterized via the self-intermediate scattering function $F_s(q,t)$ \cite{gnan2019}. Evaluating $F_s^{cr}(q,t)$ across the same range of packing fractions confirms the crossover from liquid to dynamical arrest, and the corresponding results are provided in the Supplementary Material.

\section{Conclusions}
We have investigated the order-to-disorder transition in two-dimensional systems of polydisperse repulsive disks for a range of packing fractions (or density, $\phi$) and size polydispersities ($\Delta$) using Langevin dynamics simulations. By combining local and coarse-grained hexatic order parameters with the analysis of the orientational susceptibility and of the histograms for the probability of the $\psi_6$ complex order parameter $P(\psi_6)$, we have characterised in particular the order-to-disorder phase transition driven by size polydispersity.

Across the explored densities, orientational order breaks down around a critical polydispersity $\Delta_c \approx 7\text{--}9\%$. The critical polydispersity shifts weakly with packing fraction, and its value is consistent when determined either via the susceptibility peak, or via the inflection point of $\langle |\psi_6| \rangle$ versus $\Delta$. It also aligns with earlier estimates in the literature~\cite{pronk2004,sampedro2019melting}. Beyond this threshold, macroscopic hexatic coherence is lost and the system becomes structurally disordered. Importantly, combining structural order with the dynamical observables in Fig.~\ref{fig:fig5} shows that the structurally disordered state is not always a fluid. At high $\phi$ and intermediate $\Delta$, the system can be dynamically arrested as an amorphous solid, or a glass, whereas increasing $\Delta$ or lowering $\phi$ renders the system fluid-like. In the arrested regime, the dynamics remain spatially heterogeneous, with particles caged inside hexatic grains and larger rearrangements concentrated along grain boundaries and domain walls.

As regards future research, it would be of interest to extend this statistical mechanics analysis to active matter of disks or dumbbells~\cite{cugliandolo2017,klamser2018,digregorio2022}, as well as monolayers of confluent deformable cells, which also undergo order-to-disorder and solid-to-liquid transitions~\cite{bi2016,chiang2016,loewe2020}. Whilst in cell monolayers and other model biological tissues the role of  cell shape deformability is usually highlighted, different cells and cell types likely have different target volumes, so that size polydispersity may play a role in these systems as well. In such anisotropic and active monolayers, orientational order is also enriched by nematic ordering~\cite{armengol2024,chiang2024}, which is typically induced by cell elongation or intercellular friction~\cite{chiang2024}. Exploring how size polydispersity balances the interplay between hexatic and nematic order looks like an exciting avenue for further work. 

\acknowledgments
We thank M. Arif and P. McGrath for useful discussions. We acknowledge access to the HPC resources of the ReCaS Data-Center in Bari (Italy). L.M.C   and G.G
acknowledge support from INFN/FIELDTURB project and CINECA-INFN agreement, providing access to HPC resources at CINECA.
D.M. acknowledge support from the Wellcome Trust, United Kingdom
(223097/Z/21/Z).

\bibliographystyle{eplbib}
\bibliography{biblio}



\section*{Supplementary material}

# Supplementary Material – Order-to-disorder transition in 2D polydisperse colloids

In this Supplementary Material, we discuss the simulation protocol that has been used, how the initial configurations are created, the definition of the susceptibility as used in the text, and more information about how the phase diagram was obtained.

## SIMULATION PROTOCOL AND INITIAL CONDITIONS

Every run consists of $N = 256^2$ disks in a periodic box of sides $L_x$ and $L_y$ with $L_y/L_x = \sqrt{3}/2$ to accommodate a hexatic lattice, in a non-polydisperse system. The diameters are drawn from a Gaussian distribution and then shifted and rescaled, so that their mean and standard deviation are exact in every sample, while the diameters, the initial positions and the noise differ from run to run. In random starts simulations, the particles are placed randomly in the box, and the overlap is removed via soft repulsion. The potential reported in the main is then turned on and the Langevin equation is integrated via a timestep of $dt = 5 \times 10^{-4}\tau$ and for $6000\tau$. In lattice start configurations, the disks are instead placed in the origins of a hexatic lattice. On the ordered side the two sets do not converge within the run, since random starts become polycrystals that coarsen slowly, whereas lattice starts remain single crystals. On the disordered side, the two protocols have been checked to produced equivalent results over the simulation time.

## SOLID AND HEXATIC PHASES

In the monodysperse limit, the system is expected to undergo a Kosterlitz-Thouless-Halperin-Nelson-Young (KTHNY) type ordering scenario, which involves, increasing density at fixed temperature, a first order phase transition from isotropic liquid to hexatic phase, followed by a continuous hexatic to solid phase transition.

### Orientational correlations

While the liquid phase is characterized by short range spatial and orientational correlations, the hexatic phase is characterized by short range spatial correlations and quasi-long-range orientational correlations

$$g_6(r) \;=\; \left\langle\, \psi_{6,i}\, \psi_{6,j}^{*} \,\right\rangle\Big|_{|\mathbf{r}_i - \mathbf{r}_j| = r}, \tag{S1}$$

where $\psi_{6,i}$ is the local hexatic order parameter.

The three panels of Fig.S1 show how these correlations for densities $\phi = 0.73$, $\phi = 0.74$ and $\phi = 0.76$ decay as a function of the polydispersity. Specifically, increasing density from $\phi = 0.73$ to $\phi = 0.74$ moves the transition polydispersity from 7% to 8%; whereas increasing the density further to $\phi = 0.76$ moves the transition to 10%.

All panels show the expected critical exponent $\eta_c = 1/4$ predicted by the KTHNY theory for the orientational correlations.

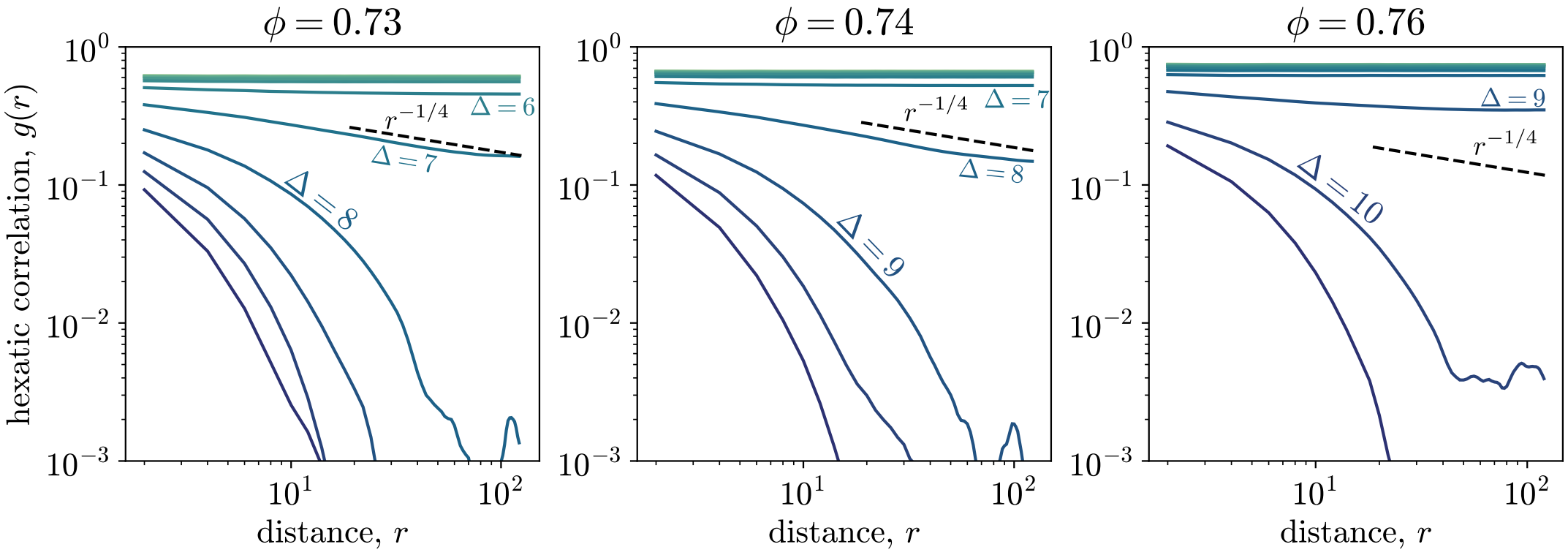


FIG. S1. Orientational correlations for $\phi = 0.73$, $\phi = 0.74$, and $\phi = 0.76$.

### Spatial correlations

The transition from hexatic to solid is characterized via the spatial correlation

$$C_{\boldsymbol{q}_0} = \langle e^{i\boldsymbol{q}_0(\boldsymbol{r}_i-\boldsymbol{r}_j)} \rangle_{r=|\boldsymbol{r}_i-\boldsymbol{r}_j|}, \tag{S2}$$

where $\boldsymbol{q}_0$ is the brightest peak of the static structure factor $S(\mathbf{q},t) = N^{-1}\sum_{i,j}^{N} e^{i\mathbf{q}\cdot(\mathbf{r}_i(t)-\mathbf{r}_j(t))}$. Liquid and hexatic phases share short range spatial correlations, whereas quasi-long-range spatial correlations characterize a solid phase. Increasing the density from $\phi = 0.73$ moves the solid transition from 4% to 7%. Increasing the density even further to $\phi = 0.76$, moves the transition up to 9%. The black dashed line shows the power law $r^{-1/3}$, representing the critical KTHNY power law for the hexatic-solid transition.

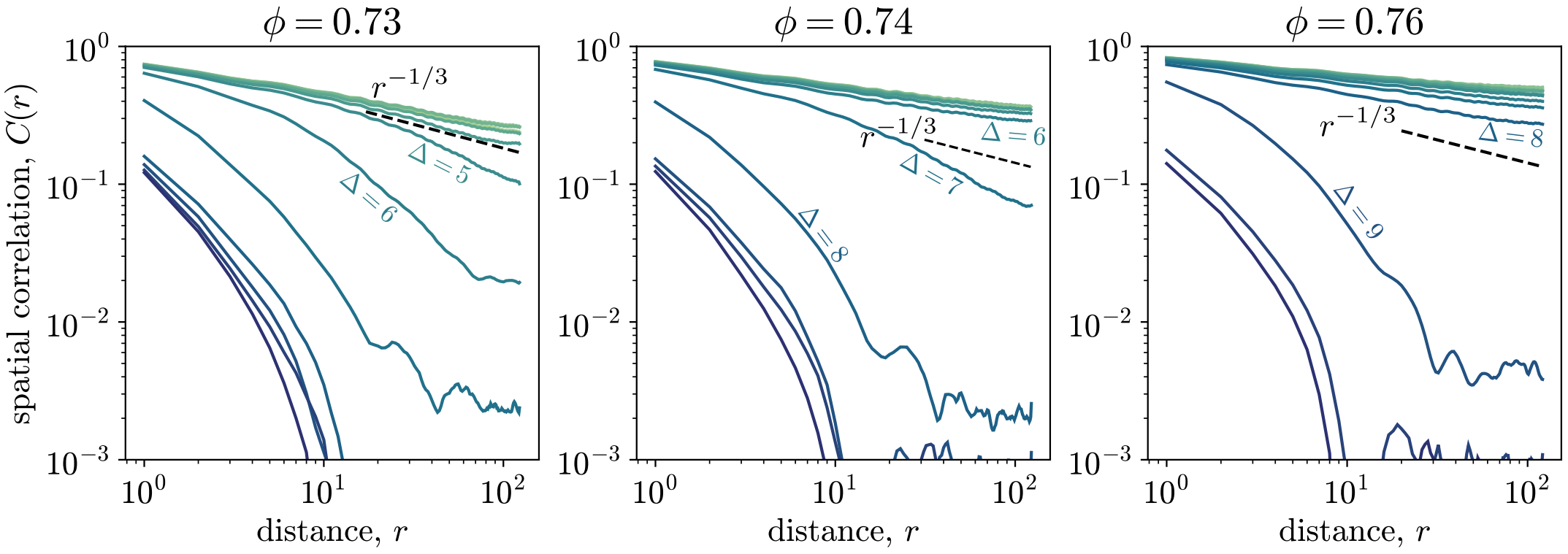



FIG. S2. Spatial correlations for $\phi = 0.73$, $\phi = 0.74$, and $\phi = 0.76$. The black dashed line shows the power law $r^{-1/3}$, representing the critical KTHNY power law for the hexatic-solid transition.

## GLASS-LIKE DYNAMICS

To characterise the crossover from fluid-like relaxation to dynamical arrest in the disordered regime above critical polydispersity, we measure both the bond-breaking correlation function $C_B(t)$ and the cage-relative self intermediate scattering function $F_s^{cr}(t)$, at fixed polydispersity $\Delta = 12\%$ and different packing fractions $\phi \in [0.7, 0.84]$. Both quantities measure the local rearrangement with respect to the neighboring particles at initial time $t = 0$. The bond-breaking correlation function

$$C_B(t) = \frac{1}{N}\sum_i \frac{n_i(t|0)}{n_i(0)}, \tag{S3}$$

measures the persistence of the particles neighbourhood, by computing the ratio between particles still within a cutoff distance $r_{ij}/\sigma_{ij} < 1.5$ at time $t$, that were Voronoi neighbours at time $t = 0$. The cage-relative self-intermediate scattering function, instead, measures the relative displacement of particle $i$ with respect to its neighbors at the initial time,

$$F_s^{cr}(t) = \langle e^{i\boldsymbol{q}\cdot\Delta\boldsymbol{r}_i^{cr}(t)} \rangle, \tag{S4}$$

where $\boldsymbol{q}$ is computed at the characteristic length $r_0 = 1$, $\Delta\boldsymbol{r}_i^{cr}(t) = \boldsymbol{r}_i(t) - \boldsymbol{r}_i(0) - \frac{1}{N}\sum_j(\boldsymbol{r}_j(t) - \boldsymbol{r}_j(0))$, and the summation runs over the $n_i$ neighbours of particle $i$ at time $t = 0$. At low packing fractions $\phi \leq 0.74$ both correlation functions decay rapidly to zero, respectively measuring the quick exchange of neighbours and the fast displacement characteristic of a liquid. Increasing the density to $\phi = 0.76$ shifts the decay to longer times, and introduces an intermediate-time shoulder in the relaxation of $F_s^{cr}(t)$, while both functions still relax completely to zero within the observation window. At $\phi = 0.78$ the glassy slowing down becomes more pronounced. $F_s^{cr}(t)$ displays a clear initial decay followed by a medium-time plateau and a long time relaxation, whereas $C_B(t)$ shows a noticeably longer relaxation time. At $\phi = 0.8$, structural relaxation is strongly suppressed as $F_s^{cr}(t)$ remains on a high plateau until

$t \approx 10^3$, and $C_B(t)$ does not decay over approximately the same time. At higher densities, $\phi \geq 0.82$, both functions remain mostly flat close to unity throughout the entire simulated time window. The two combined results show how an increase in packing fraction drives the disordered liquid into a dynamically arrested glass-like state for $\phi \gtrsim 0.8$.

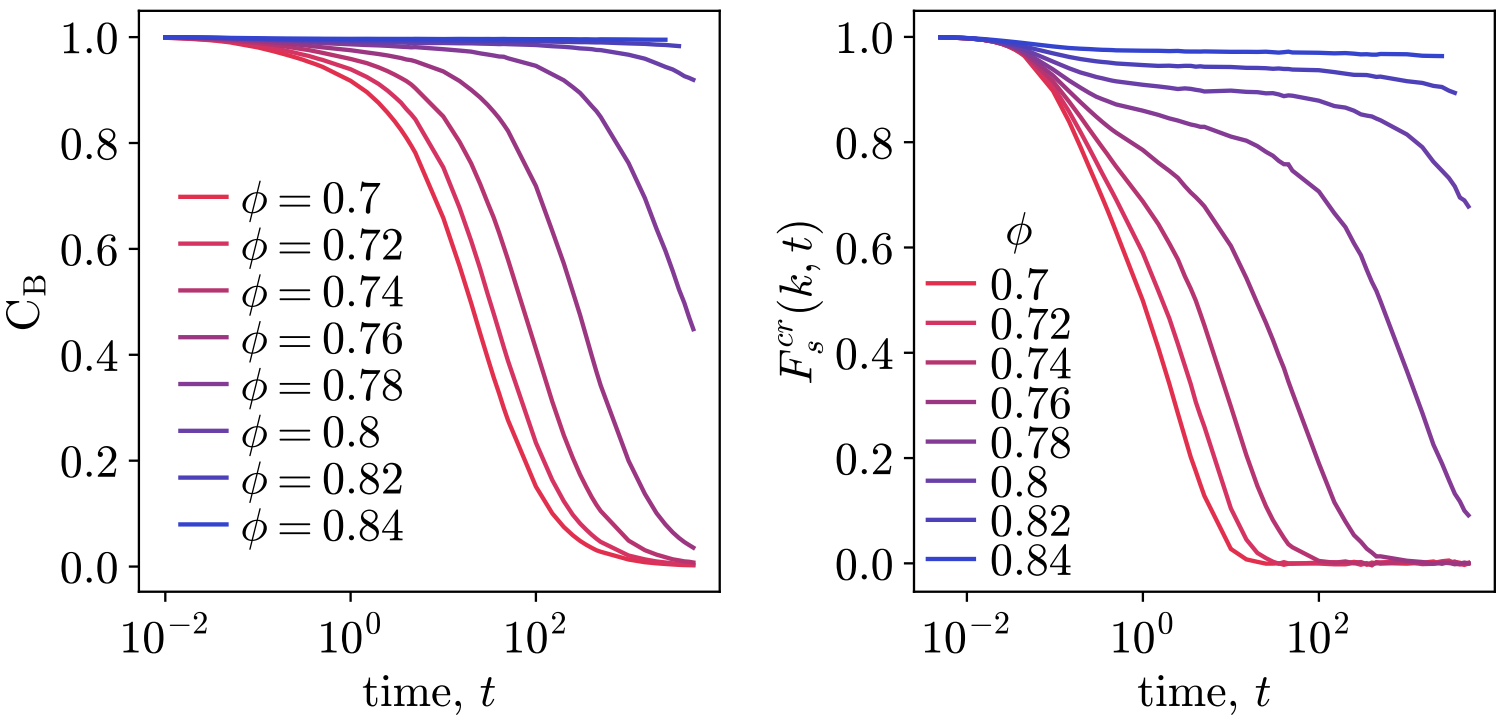


FIG. S3. Plot of the bond-breaking correlation function $C_B(t)$ (left) and the cage-relative self intermediate scattering function $F_s^{cr}(t)$ (right), at fixed polydispersity $\Delta = 12\%$ and different packing fractions (see caption).


\end{document}